\documentclass[letterpaper]{article} % DO NOT CHANGE THIS
\usepackage{aaai2027} % Camera-ready mode
\usepackage[hyphens]{url}            % DO NOT CHANGE THIS
\usepackage{graphicx}                % DO NOT CHANGE THIS
\usepackage{natbib}                  % DO NOT CHANGE THIS
\usepackage{caption}                 % DO NOT CHANGE THIS
\usepackage{amsmath}
\usepackage{amssymb}
\usepackage{booktabs}
\usepackage{multirow}

\title{ADEPT: Adaptive Dual-Path Evolution with Per-User Tuning\\
for Graph-Based Recommendation}

\author{%
  Xiaolong Luo\textsuperscript{\rm 1,3},
  Bo Liu\textsuperscript{\rm 2},
  Zihao Huang\textsuperscript{\rm 3},
  Shichao Zhang\textsuperscript{\rm 4},
  Jingqi Ye\textsuperscript{\rm 5},
  Fujun Han\textsuperscript{\rm 6}\corresponding
}
\affiliations{\textsuperscript{\rm 1} City University of Hong Kong \textsuperscript{\rm 2} Jilin University \textsuperscript{\rm 3} Southwest University \textsuperscript{\rm 4} Sichuan University\\ \textsuperscript{\rm 5} University of Science and Technology of China \textsuperscript{\rm 6} The Chinese University of Hong Kong, Shenzhen \\
  frankluo108@gmail.com, liubo1022@mails.jlu.edu.cn, huangzihhhh@gmail.com, sczhang@stu.scu.edu.cn, amzingye@mail.ustc.edu.cn, hanfujun@cuhk.edu.cn}

\begin{document}

\maketitle

% \begin{document}

% \maketitle

\begin{abstract}
Graph-based recommendation has become a fundamental paradigm of modern recommender systems with broad real-world applications. To improve recommendation capability, previous works have mainly focused on enriching user and item representations with LLM-derived semantic knowledge or retrieving compact personalized subgraphs. However, these existing works neglect two key factors, i.e., user heterogeneity and complementary information, which limit their effectiveness across users of varying activity levels and interaction densities. To address these limitations, we propose an \textbf{A}daptive \textbf{D}ual-Path \textbf{E}volution framework with \textbf{P}er-User \textbf{T}uning for Graph-Based Recommendation, termed ADEPT. ADEPT consists of three novel and effective strategies. Specifically, we first design an Adaptive Granularity Subgraph Construction to learn user-specific subgraph granularities from coverage-based pseudo-labels. Then, a Dual-Path Graph Evolution with Contrastive Learning strategy is proposed to simultaneously preserve low-frequency collaborative commonality and high-frequency user-specific distinctions during subgraph propagation. Finally, we develop a Per-User Calibrated Multi-Signal Inference strategy to fuse structural, collaborative, and semantic scores with per-user calibration, making each signal's contribution adapt to the user's score distribution. Comprehensive experiments and comparisons are conducted across 3 benchmark datasets and 10 competitive baselines. The results demonstrate that ADEPT consistently outperforms these baselines on multiple metrics and achieves promising recommendation performance. 

\end{abstract}

\begin{links}
    \link{Code}{https://github.com/frank66884/ADEPT}
\end{links}

\section{Introduction}
\label{sec:intro}

Graph-based recommendation has become a fundamental paradigm for modeling user-item interactions in modern recommendation systems. By representing users and items as a bipartite graph, graph neural networks (GNNs), such as LightGCN~\cite{he2020lightgcn}, improve collaborative filtering (CF)~\cite{rendle2009bpr,he2017ncf} by propagating embeddings over interaction edges and capturing high-order collaborative signals. Nevertheless, pure CF and GNN-based methods remain constrained by behavioral data alone, \textit{i.e.}, they are vulnerable to cold-start users and items, and they cannot fully exploit the semantic knowledge contained in item attributes and user profiles.

Fortunately, large language models (LLMs) provide a promising way to relieve this semantic bottleneck by injecting world knowledge, commonsense reasoning, and natural-language understanding into recommendation~\cite{llmrec}. Among recent solutions, the coarse-to-fine retrieval paradigm~\cite{corona} is particularly effective. It uses LLM-based reasoning to progressively narrow the full interaction graph into a compact personalized subgraph. A GNN ranker then operates on the retrieved subgraph. This paradigm offers a foundation because it combines semantic reasoning from LLMs with structural modeling from GNNs.

\begin{figure}[t]
\centering
\includegraphics[width=0.95\linewidth]{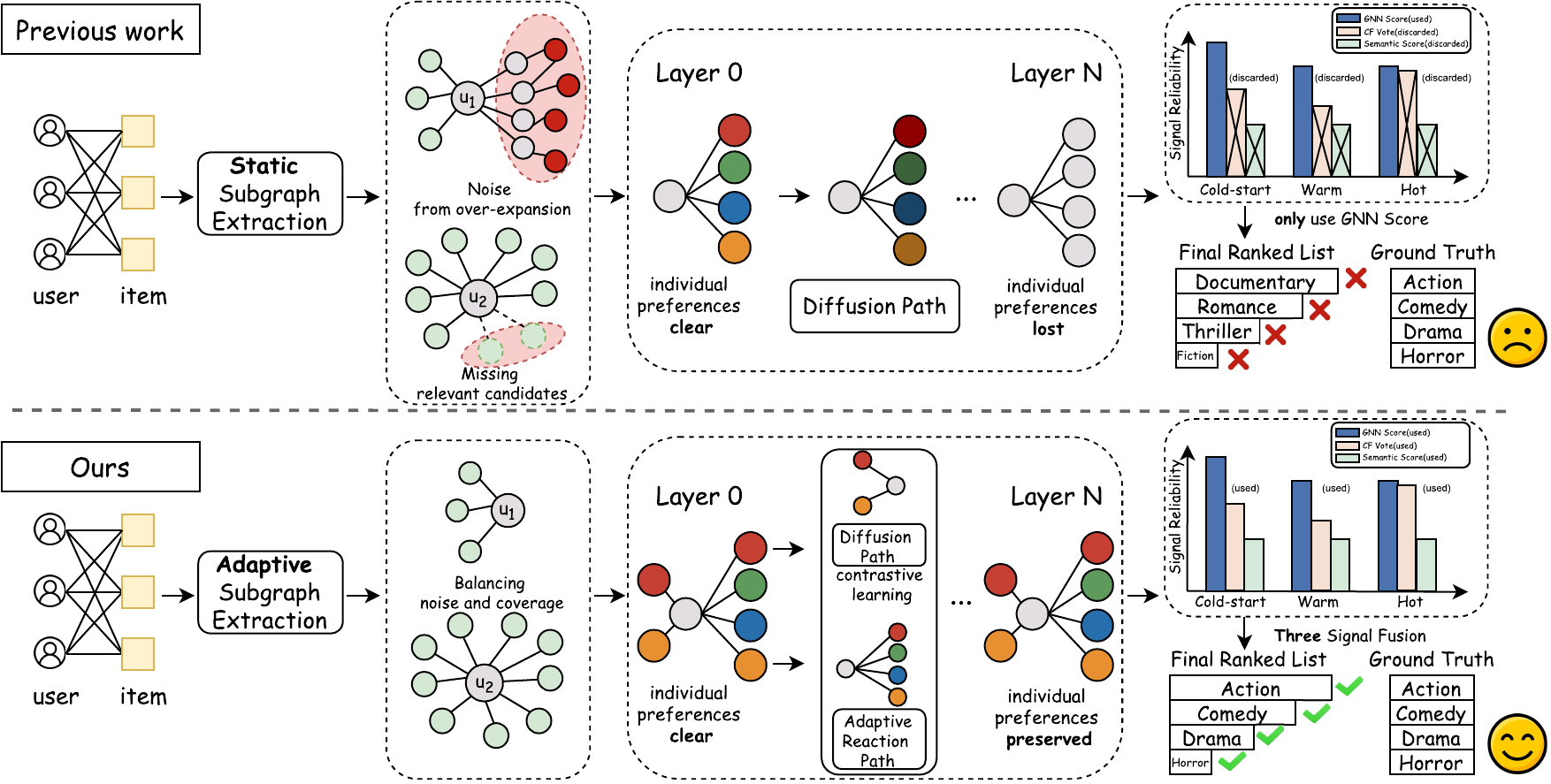}
\caption{Illustration of key limitations in existing coarse-to-fine graph recommendation pipelines. (a) A fixed neighborhood size may over-retrieve noisy neighbors for some users while missing relevant candidates for others, causing biased or incomplete subgraphs. (b) Standard low-pass message passing progressively smooths out individual user features, weakening personalized ranking. (c) GNN-only inference ignores complementary information from semantic, collaborative, and structural signals across users, leading to unstable predictions.}
\label{limitation}
\end{figure}

However, existing coarse-to-fine frameworks neglect user heterogeneity and complementary information. First, subgraph construction assigns a globally fixed neighborhood size $K$ to all users. This ignores that retrieval quality varies substantially with user activity. Any single $K$ can over-retrieve noisy neighbors for some users while missing critical candidates for others. Second, standard low-pass GNN propagation on the retrieved subgraph progressively smooths user representations toward community-level averages. It suppresses the high-frequency signals that encode individual preferences and weakens the distinctions needed for personalized ranking. Third, final ranking often relies on a single GNN structural score. This leaves complementary semantic evidence from LLMs and neighborhood collaborative evidence from CF largely untapped during inference. As illustrated in Figure~\ref{limitation}, each limitation reflects a missed opportunity to use available signals adaptively: at subgraph construction, graph propagation, and final ranking.

To address these limitations, we propose \textbf{ADEPT} (\textbf{A}daptive \textbf{D}ual-Path \textbf{E}volution framework with \textbf{P}er-User \textbf{T}uning). ADEPT is built on three complementary strategies. First, Adaptive Granularity Subgraph Construction learns user-specific subgraph granularities from coverage-based pseudo-labels, so that each user receives a subgraph size that balances candidate coverage and noise. Second, Dual-Path Graph Evolution with Contrastive Learning decomposes propagation into complementary low-frequency and high-frequency paths. It preserves collaborative commonality while retaining user-specific distinctions during subgraph propagation. Finally, Per-User Calibrated Multi-Signal Inference fuses structural, collaborative, and semantic scores after per-user calibration, allowing each signal's contribution to adapt to the user's score distribution. In this way, ADEPT explicitly models user heterogeneity and complementary information at every stage of the pipeline. \par

In total, our contributions are summarized as follows:
\begin{itemize}
\item \textbf{Refined Coarse-to-Fine Architecture.} We propose ADEPT, a recommendation framework that refines the conventional coarse-to-fine architecture. It adapts subgraph construction, graph propagation, and final inference to each user's local context.

\item \textbf{Three Synergistic Designs.} We introduce Adaptive Granularity Subgraph Construction, Dual-Path Graph Evolution with Contrastive Learning, and Per-User Calibrated Multi-Signal Inference. These components address heterogeneous retrieval scope, over-smoothing during propagation, and heterogeneous signal scales, respectively.

\item \textbf{Comprehensive Experimental Evaluation.} We conduct extensive experiments and comparisons on multiple benchmark datasets. The results show that ADEPT outperforms competitive approaches and support the contribution of each proposed component.

\end{itemize}

\section{Related Work}
\label{sec:related}

\noindent \textbf{Graph-based Collaborative Filtering.} Graph neural networks (GNNs) have become a mainstream solution for collaborative filtering by learning representations from user-item interaction graphs, \textit{e.g.}, NGCF~\cite{wang2019ngcf}, LightGCN~\cite{he2020lightgcn}, GCCF~\cite{chen2020gccf}, LightGCL~\cite{cai2023lightgcl}, and GraphPro~\cite{graphpro}. Although these methods effectively capture high-order collaborative signals, they typically operate on the full interaction graph and rely on behavioral data. They are therefore vulnerable to sparsity and cold-start issues. Recent retrieval-based methods construct personalized subgraphs with LLM guidance and achieve promising performance, \textit{e.g.}, G-Retriever~\cite{he2024gretriever} and CORONA~\cite{corona}. Yet they still commonly use a fixed retrieval scope across users. ADEPT instead learns user-specific granularities for adaptive subgraph construction in graph-based recommendation.

\noindent \textbf{LLM-enhanced Recommendation.} Large Language Models (LLMs) have been increasingly introduced into recommender systems~\cite{zhao2023survey}, including post-filtering re-ranking or feature enrichment, \textit{e.g.}, TALLRec~\cite{bao2023tallrec}, LLMRec~\cite{llmrec}, and MLLMRec~\cite{dang2026mllmrec}, as well as pre-filtering data augmentation or knowledge distillation, \textit{e.g.}, SAID~\cite{said}, Laser~\cite{laser}, and CoLLM~\cite{zhang2025collm}. However, many existing frameworks either use LLMs mainly as auxiliary semantic encoders or discard semantic evidence during final GNN-based inference. Therefore, in this paper, our ADEPT builds upon the coarse-to-fine graph recommendation paradigm and explicitly reuses LLM semantic similarity at inference, together with neighborhood collaborative votes and GNN structural scores.

\noindent \textbf{Graph Contrastive Learning for Recommendation.} Self-supervised contrastive learning has been widely adopted to improve the robustness of graph-based recommendation, including stochastic graph augmentations~\cite{sgl}, latent-space perturbation~\cite{yu2022simgcl}, frequency-aware reaction-diffusion views~\cite{rdgcl}, and relation-aware diffusion-asymmetric views~\cite{Huang_2026}. Unlike methods based on full-graph recommendation, our ADEPT adapts reaction-diffusion contrastive learning to small, personalized subgraphs produced by the coarse-to-fine retrieval pipeline, where deterministic frequency-based views can provide stable regularization without random graph perturbations.

\section{Proposed Framework and Method}
 
\subsection{Problem Definition}
 
\noindent Let $\mathcal{U}$ and $\mathcal{V}$ denote the sets of users and items, with $|\mathcal{U}|=M$ and $|\mathcal{V}|=N$. The user-item interaction matrix is $\mathbf{R}\in\{0,1\}^{M\times N}$, where $R_{uv}=1$ indicates that user $u$ has interacted with item $v$. Each user $u$ is associated with a precomputed LLM embedding $\mathbf{f}_u\in\mathbb{R}^{d_0}$, and each item $v$ with a multi-attribute LLM embedding $\mathbf{f}_v\in\mathbb{R}^{d_0}$ obtained by averaging its attribute-level embeddings (e.g., title, year, director, country, language) encoded by text-embedding-ada-002 ($d_0 = 1536$):
\begin{equation}
 \mathbf{f}_v = \frac{1}{|\mathcal{A}|}\sum_{a\in\mathcal{A}} \mathbf{f}_v^{(a)},
\end{equation}
where $\mathcal{A}$ is the set of item attributes. Given a target user $u$, the goal is to produce a ranked list of items that $u$ is likely to interact with.

\begin{figure*}[htbp]
  \centering
  \includegraphics[width=0.95\linewidth]{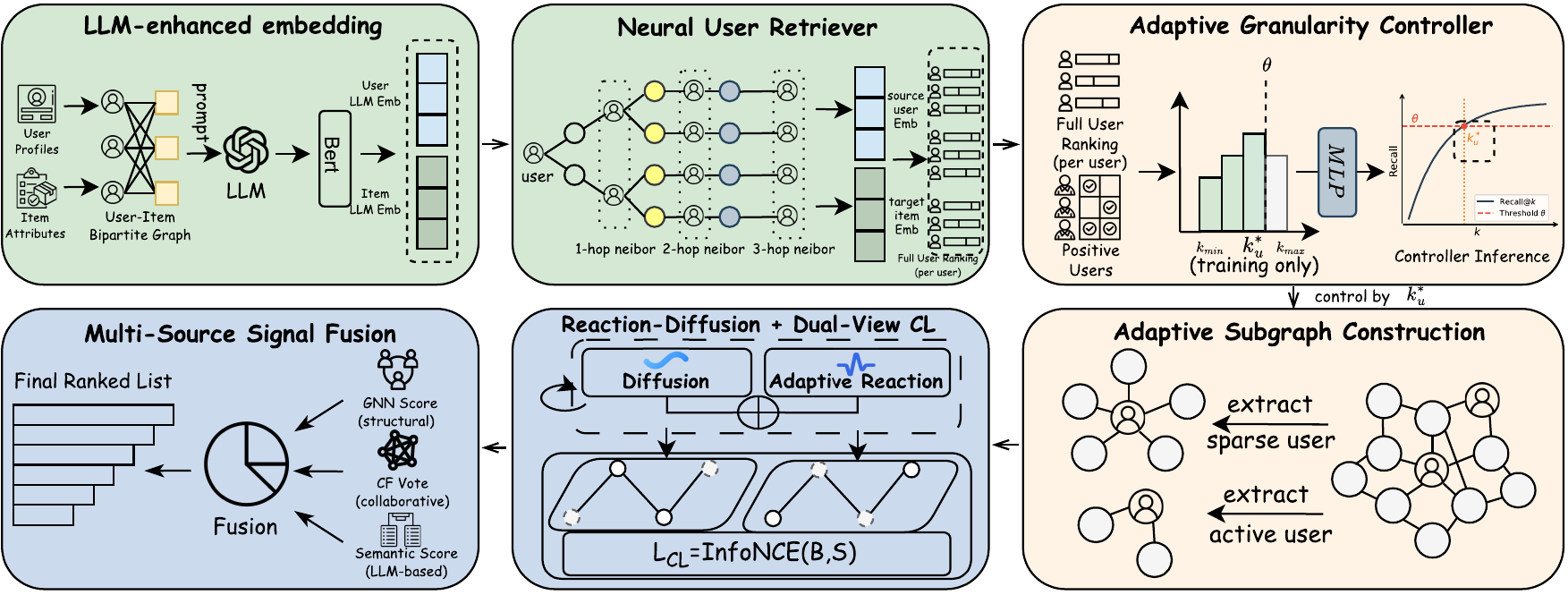}
  \caption{The overall framework of ADEPT. User profiles and item attributes are prompted through an LLM and encoded to obtain the user/item LLM embeddings (Appendix A). These embeddings, together with the bipartite interaction graph, are fed into a \emph{Neural User Retriever} to produce a full user ranking. An \emph{Adaptive Granularity Controller} translates this ranking into per-user pseudo-labels and trains an MLP to predict personalized subgraph size $k_u^*$, controlling which neighbors are extracted for sparse vs.\ active users. Within each personalized subgraph, \emph{Reaction-Diffusion} evolution decomposes message passing into a low-pass diffusion path and a high-pass reaction path; their outputs are aligned via InfoNCE as dual contrastive views. Finally, \emph{Multi-Source Signal Fusion} calibrates and combines GNN scores, CF vote counts, and semantic similarity to produce the final ranked list.}
  \label{framework}
\end{figure*}

\subsection{Framework Overview}
As shown in Figure~\ref{framework}, ADEPT processes each target user in three stages. First, the user/item LLM embeddings and bipartite interaction graph are fed into a neural retriever, which produces a full user ranking. The Adaptive Granularity Subgraph Construction (AG) module then predicts a personalized neighborhood size $k_u$ and extracts the corresponding subgraph. Second, the Dual-Path Graph Evolution with Contrastive Learning (DualEvo/CL) module propagates embeddings through complementary diffusion and reaction paths under contrastive self-supervision. Third, Per-User Calibrated Multi-Signal Inference (MSF) combines the evolved embeddings with neighborhood CF votes (CF) and LLM semantic similarity (Sem). It calibrates and fuses these three signals into the final ranked list.

Although the controller parameters, reaction parameters, and fusion weights are shared across users, the retrieved neighborhoods, degree-dependent updates, and calibrated scores vary with each user's observed context. This enables context-dependent adaptation without learning user-specific fusion weights. The following subsections detail the three modules.

\subsection{Adaptive Granularity Subgraph Construction}
In previous work~\cite{corona}, all users share a fixed neighborhood size $K$ for subgraph construction. However, users differ substantially in activity level, so the same retriever ranks their co-interaction neighbors with different reliability. For active users, truly relevant neighbors tend to concentrate near the top of the ranking. For sparse users, they may occur deeper in the ranking and be interleaved with noise. Consequently, a fixed $K$ can retrieve many irrelevant neighbors for active users while missing useful candidates for sparse users. We therefore learn a personalized granularity $k_u$ for each user.

%\subsubsection{Pseudo-Label Generation}
\noindent \textbf{Pseudo-Label Generation.}
\noindent To supervise the granularity controller, we first generate an optimal granularity label for each user from the full ranking produced by the retriever. Let $\text{Top}_k(u)$ denote the top-$k$ users in the retriever's ranked list for user $u$. Let $\mathcal{P}_u$ be the set of training-set positive users, namely users who co-interacted with at least one item also interacted with by $u$. We define the pseudo-label $k_u^*$ as the smallest $k$ for which the retrieved user set covers at least a fraction $\theta$ of $\mathcal{P}_u$:
\begin{equation}
 k_u^* = \arg\min_{k \in \mathcal{K}} \left\{ k \;\middle|\; \frac{|\mathcal{P}_u \cap \text{Top}_k(u)|}{|\mathcal{P}_u|} \geq \theta \right\},
 \label{eq:pseudo_label}
\end{equation}
where $\mathcal{K} = \{k_{\min}, k_{\min}+\Delta, \ldots, k_{\max}\}$ is a discrete search grid. If no $k$ satisfies the condition, $k_u^*$ is set to $k_{\max}$. Crucially, this process uses only training-set interaction data and the retriever's ranking, so no test information is leaked.
 
\noindent This proxy objective is motivated by the fact that a retrieved user who co-interacted with the same item is likely to share relevant preferences with $u$. Their interaction histories can therefore provide high-quality candidate items. Maximizing coverage of these co-interaction users improves the likelihood that the resulting subgraph contains useful collaborative evidence.

%\subsubsection{Granularity Controller}
\noindent \textbf{Granularity Controller.}
\noindent The pseudo-labels $k_u^*$ are available only for training users. We therefore train a lightweight MLP controller that predicts $k_u$ from observable user features at inference time. The controller takes the user's LLM embedding $\mathbf{f}_u$ and two normalized statistical features as input:
\begin{equation}
 \mathbf{s}_u = \left[\, \widetilde{|\mathcal{N}(u)|},\; \widetilde{\mathrm{deg}_\mathcal{U}(u)} \,\right] \in \mathbb{R}^2,
\end{equation}
where $|\mathcal{N}(u)|$ is the number of items user $u$ has interacted with. $\mathrm{deg}_\mathcal{U}(u) = |\{u' : \mathcal{N}(u)\cap\mathcal{N}(u')\neq\emptyset\}|$ is the number of neighboring users who share at least one item with $u$, and $\widetilde{\cdot}$ denotes z-score normalization. The predicted granularity is:\begin{equation}
 \hat{k}_u = k_{\min} + (k_{\max} - k_{\min}) \cdot \sigma\!\left(\mathrm{MLP}([\mathbf{f}_u \| \mathbf{s}_u])\right),
 \label{eq:controller}
\end{equation}
where $\sigma(\cdot)$ is the sigmoid function, which naturally maps the unbounded MLP output into the feasible range $[k_{\min}, k_{\max}]$ without requiring explicit clipping. The controller is trained to minimize the mean squared error between its predictions and the pseudo-labels over the training users $\mathcal{U}_{\text{tr}} \subseteq \mathcal{U}$:\begin{equation}
 \mathcal{L}_{\text{ctrl}} = \frac{1}{|\mathcal{U}_{\text{tr}}|}\sum_{u\in\mathcal{U}_{\text{tr}}} \left(\hat{k}_u - k_u^*\right)^2.
 \label{eq:ctrl_loss}
\end{equation}
At inference, the per-user granularity is obtained as $k_u = \mathrm{round}(\hat{k}_u)$.

%\subsubsection{Subgraph Construction}
\noindent \textbf{Subgraph Construction.}
Given the predicted $k_u$, the personalized subgraph for user $u$ is constructed as:\begin{equation}
 \mathcal{U}_u = \{u\} \cup \mathrm{Top}_{k_u}(u), \quad
 \mathcal{V}_u = \bigcup_{u'\in\mathcal{U}_u} \mathcal{N}(u'),
\end{equation}
The edge set $\mathcal{E}_u$ comprises all bipartite interactions between nodes in $\mathcal{U}_u$ and $\mathcal{V}_u$, forming the personalized subgraph $\mathcal{G}_u = (\mathcal{U}_u, \mathcal{V}_u, \mathcal{E}_u)$.

\subsection{Dual-Path Graph Evolution with Contrastive Learning}
Standard LightGCN~\cite{he2020lightgcn} performs iterative low-pass smoothing via $\mathbf{E}^{(k+1)}=\bar{\mathbf{A}}\mathbf{E}^{(k)}$. Each step averages a node embedding toward its neighborhood mean. This captures community-level collaborative signals, but it also suppresses high-frequency components that encode differences between individual users. Such components are important for personalized recommendation. Moreover, LightGCN provides no self-supervised signal: all supervision comes from sparse positive interactions. This can lead to overfitting on small personalized subgraphs. Building on prior work~\cite{rdgcl}, we address these issues by adapting reaction-diffusion contrastive learning to personalized subgraphs with node-adaptive reaction strengths.

%\subsubsection{Dual-Path Graph Evolution}
\noindent \textbf{Dual-Path Graph Evolution.}
\noindent Node embeddings are initialized from SVD-projected LLM features: $\mathbf{e}_u^{(0)} = \mathbf{W}_{\text{svd}}(\mathbf{f}_u - \bar{\mathbf{f}})$, where $\mathbf{W}_{\text{svd}}\in\mathbb{R}^{d\times d_0}$ projects the high-dimensional LLM embeddings to a compact $d$-dimensional space via the top-$d$ right singular vectors of the centered joint feature matrix.

At each evolution step $t$, we first diffuse embeddings over the symmetrically normalized adjacency matrix $\bar{\mathbf{A}}$ of $\mathcal{G}_u$. We then apply the same propagation to the diffused signal and use the residual as the reaction term:\begin{align}
 \mathbf{B}^{(t)} &= \bar{\mathbf{A}}\,\mathbf{E}^{(t)}, \label{eq:diffusion} \\
 \mathbf{R}^{(t)} &= \mathbf{B}^{(t)} - \bar{\mathbf{A}}\,\mathbf{B}^{(t)} = (\mathbf{I} - \bar{\mathbf{A}})\,\mathbf{B}^{(t)}. \label{eq:reaction}
\end{align}
The diffusion component $\mathbf{B}^{(t)}$ is a standard graph convolution that acts as a low-pass filter and captures shared preferences among similar users. The reaction component $\mathbf{R}^{(t)}$ applies the graph Laplacian to the already-diffused signal $\mathbf{B}^{(t)}$. It recovers higher-frequency structure that an additional diffusion step would smooth away. Because local degrees vary across users and items, we replace a single global reaction strength with a node-adaptive one:\begin{equation}
 \alpha_i = \sigma\!\left(a + \frac{b}{\sqrt{\deg_{\mathcal{G}_u}(i)}}\right),
 \label{eq:adaptive_alpha}
\end{equation}
where $\deg_{\mathcal{G}_u}(i)$ is node $i$'s degree within the personalized subgraph and $a,b\in\mathbb{R}$ are two learnable scalars shared across all users. This parameterization lets the model assign different reaction strengths to sparse and dense nodes. In practice, sparse nodes (\textit{e.g.}, long-tail items or cold-start users) receive a larger $\alpha_i$ and retain more high-frequency signal, whereas dense nodes receive a smaller $\alpha_i$ and rely relatively more on diffusion. The embeddings then evolve via explicit Euler discretization with a fixed step size $\Delta t$:\begin{equation}
 \mathbf{E}^{(t+1)} = \mathbf{E}^{(t)} + \Delta t\Bigl[\bigl(\mathbf{B}^{(t)} - \mathbf{E}^{(t)}\bigr) + \boldsymbol{\alpha}\odot\mathbf{R}^{(t)}\Bigr],
 \label{eq:evolution}
\end{equation}
where $\boldsymbol{\alpha}$ collects the per-node $\alpha_i$ from Eq.~\eqref{eq:adaptive_alpha} and $\odot$ denotes row-wise scaling. The first bracketed term drives each node toward its diffused state, while the second injects a node-adaptive amount of high-frequency correction. After $T$ steps, the last state $\mathbf{E}^{(T)}$ is used directly as the scoring embedding.

%\subsubsection{Dual-View Contrastive Self-Supervision}
\noindent \textbf{Dual-View Contrastive Self-Supervision.}
The diffusion and reaction paths produce two structurally distinct views of the same subgraph without stochastic data augmentation. This distinction is important. Prior contrastive methods~\cite{sgl} often rely on random edge dropping or feature masking to create views. Our views are instead deterministically defined by complementary frequency bands of the graph signal, making their relationship explicit and semantically meaningful. We apply InfoNCE~\cite{oord2018representation} between the accumulated diffusion view $\bar{\mathbf{B}} = \mathbf{E}^{(0)} + \sum_{t=0}^{T-1}\mathbf{B}^{(t)}$ and reaction view $\bar{\mathbf{S}} = \mathbf{E}^{(0)} + \sum_{t=0}^{T-1}\mathbf{R}^{(t)}$:\begin{equation}
 \mathcal{L}_{\text{CL}} = -\sum_{i=1}^{N_{\text{sub}}} \log \frac{\exp\bigl(\mathrm{sim}(\bar{\mathbf{B}}_i, \bar{\mathbf{S}}_i)/\tau_{\text{cl}}\bigr)}{\sum_{j=1}^{N_{\text{sub}}}\exp\bigl(\mathrm{sim}(\bar{\mathbf{B}}_i, \bar{\mathbf{S}}_j)/\tau_{\text{cl}}\bigr)},
 \label{eq:infonce}
\end{equation}
where $\mathrm{sim}(\cdot,\cdot)$ denotes cosine similarity and $\tau_{\text{cl}}$ is the contrastive temperature. The loss is computed separately for users and items and averaged. By forcing the model to align the two views at the node level, this objective encourages representations that are invariant to the choice of propagation style, thereby improving robustness and generalization.

\subsection{Per-User Calibrated Multi-Signal Inference}
The prior framework produces final scores solely from the GNN inner product. Although the GNN score is the most reliable signal across user groups (Appendix D), relying on it alone discards complementary evidence. CF vote counts and LLM semantic similarity capture information that the GNN embedding may not fully represent. This is particularly relevant for cold-start users and long-tail items, whose sparse interaction histories can yield less reliable GNN embeddings. We therefore propose a per-user calibrated signal fusion mechanism. It normalizes and combines the three signals for each user, while retaining shared fusion weights.

\noindent \textbf{Per-User Signal Calibration.}
At inference time, we construct three complementary scoring signals for each candidate item $v$ of user $u$. The GNN score $s_{uv}^{\text{GNN}}=\mathbf{e}_u^\top\mathbf{e}_v$ captures structural proximity within the subgraph. The CF vote count:\begin{equation}
 s_{uv}^{\text{CF}} = \bigl|\{u'\in\mathrm{Top}_{k_u}(u) \mid R_{u'v}=1\}\bigr|,
\end{equation}
counts how many of the retrieved similar users have interacted with item $v$, providing a direct measure of item popularity within user $u$'s neighborhood — a direct collaborative signal independent of the GNN's learned parameters. The semantic score:\begin{equation}
 s_{uv}^{\text{sem}} = \cos(\mathbf{f}_u, \mathbf{f}_v),
\end{equation}
measures the direct semantic alignment between user and item LLM embeddings, capturing preference patterns that the graph structure may not fully encode.

Crucially, the three signals have different value ranges and distributions across users. A cold-start user may have near-zero CF votes but high-variance semantic scores, whereas an active user may exhibit the opposite pattern. Directly combining raw scores would allow the signal with the largest magnitude to dominate regardless of its informativeness. We therefore apply \emph{per-user min-max calibration} to each signal independently:\begin{equation}
 \bar{s}_{uv}^{(\cdot)} = \frac{s_{uv}^{(\cdot)} - \min_{v'\in\mathcal{C}_u} s_{uv'}^{(\cdot)}}{\max_{v'\in\mathcal{C}_u} s_{uv'}^{(\cdot)} - \min_{v'\in\mathcal{C}_u} s_{uv'}^{(\cdot)} + \epsilon},
 \label{eq:calibration}
\end{equation}
where $\mathcal{C}_u$ is user $u$'s candidate set and $\epsilon$ is a small constant for numerical stability. This calibration serves two purposes. First, it maps all signals to a common $[0,1]$ scale, making the fusion weights directly comparable. Second, it adapts each signal's effective contribution. If a signal assigns the same score to all candidate items of a user, it provides no information for ranking them and is therefore mapped to zero by calibration.

%\subsubsection{Adaptive Fusion}
\noindent \textbf{Adaptive Fusion.}
The calibrated signals are combined as:\begin{equation}
 \hat{y}_{uv} =  \beta\cdot\bar{s}_{uv}^{\text{CF}} + \gamma\cdot\bar{s}_{uv}^{\text{sem}}+
 (1-\beta-\gamma)\cdot\bar{s}_{uv}^{\text{GNN}},
 \label{eq:hybrid}
\end{equation}
where $\beta$ and $\gamma$ are global weights tuned on the validation set. Although these weights are shared across users, the calibration in Eq.~\eqref{eq:calibration} makes each signal's \emph{effective} contribution depend on the user's score distribution. This provides per-user score calibration without learning user-specific weights. Such weights would be expensive to tune and prone to overfitting on sparse user histories.

\subsection{Training Objective}
The overall GNN training loss combines the sampled softmax ranking loss with the dual-view contrastive loss:\begin{equation}
 \mathcal{L} = \mathcal{L}_{\text{rank}} + \lambda_{\text{CL}}\,\mathcal{L}_{\text{CL}},
 \label{eq:total_loss}
\end{equation}
where, letting $\mathcal{D} = \{v^+\} \cup \mathcal{D}^-$:\begin{equation}
 \mathcal{L}_{\text{rank}} = -\frac{\mathbf{e}_u^\top\mathbf{e}_{v^+}}{\tau_r} + \log\!\sum_{v\in\mathcal{D}}\exp\!\left(\frac{\mathbf{e}_u^\top\mathbf{e}_{v}}{\tau_r}\right),
 \label{eq:softmax_loss}
\end{equation}
$\mathcal{D}^-$ is the set of sampled negative items, $\tau_r$ is the ranking temperature, and $\lambda_{\text{CL}}$ is the contrastive loss weight.
\section{Experiments}
\label{sec:experiments}

\subsection{Experimental Setup}
%\subsubsection{Implementation Details}
\noindent \textbf{Implementation Details.}
We follow the same LLM retrieval setup as CORONA~\cite{corona}. The key hyperparameters of ADEPT are: reaction-diffusion evolution steps $T = 4$, contrastive loss weight $\lambda_{\text{CL}} = 1.0$, embedding dimension $d \in \{128, 384\}$, coverage threshold $\theta=0.7$, and fusion weights $\beta, \gamma$ tuned per dataset. All experiments are conducted on 8 NVIDIA RTX 3090 GPUs, and full per-dataset settings are provided in Appendix B. \par
\noindent \textbf{Datasets and Metrics.}
%\subsubsection{Datasets and Metrics} 
Following prior work~\cite{llmrec,rlmrec}, we evaluate on three benchmark datasets: Netflix, Steam, and Amazon-book (details in Appendix C). We adopt Recall@$K$ and NDCG@$K$ ($K \in \{10, 20, 50\}$) as evaluation metrics~\cite{corona}.\par
%\subsubsection{Baseline and SOTA methods} 
\noindent \textbf{Baselines and State-of-the-Art Methods.} We compare ADEPT with 10 representative baselines across two categories: (1) Graph-based methods: LightGCN~\cite{he2020lightgcn}, SimGCL~\cite{yu2022simgcl}, LightGCL~\cite{cai2023lightgcl}, RDGCL~\cite{rdgcl}, RaDAR~\cite{Huang_2026}; (2) LLM-enhanced methods: LATTICE~\cite{lattice}, MMSSL~\cite{mmssl}, RLMRec~\cite{rlmrec}, LLMRec~\cite{llmrec}, CORONA~\cite{corona}. All baselines follow their publicly available implementations or the settings reported in their original papers, and are evaluated under the same data splits and metrics.

\begin{table*}[t]
\centering
\small
\renewcommand\arraystretch{1}
\setlength{\tabcolsep}{6pt}
\begin{tabular}{l|c|c|cccccc}
%\toprule
\hline
Methods & Venue & Datasets & R@10 & R@20 & R@50 & N@10 & N@20 & N@50 \\ \hline
LightGCN~\cite{he2020lightgcn} & SIGIR & \multirow{11}{*}{Netflix} & 0.0488 & 0.0775 & 0.1350 & 0.0223 & 0.0296 & 0.0409 \\
LightGCL~\cite{cai2023lightgcl} & ICLR & & 0.0496 & 0.0754 & 0.1149 & 0.0240 & 0.0304 & 0.0383 \\
SimGCL~\cite{yu2022simgcl} & SIGIR & & 0.0520 & 0.0770 & 0.1203 & 0.0252 & 0.0316 & 0.0402 \\
RDGCL~\cite{rdgcl} & arXiv & & 0.0493 & 0.0715 & 0.1274 & 0.0237 & 0.0293 & 0.0404 \\
RaDAR~\cite{Huang_2026} & WWW & & 0.0570 & 0.0932 & \underline{0.1608} & 0.0273 & 0.0364 & \underline{0.0497} \\
\cline{1-2}\cline{4-9}
RLMRec~\cite{rlmrec} & WWW & & 0.0401 & 0.0759 & 0.1436 & 0.0171 & 0.0261 & 0.0394 \\
LATTICE~\cite{lattice} & ACM MM & & 0.0413 & 0.0731 & 0.1289 & 0.0120 & 0.0259 & 0.0373 \\
MMSSL~\cite{mmssl} & WWW & & 0.0455 & 0.0781 & 0.1253 & 0.0190 & 0.0272 & 0.0365 \\
LLMRec~\cite{llmrec} & WSDM & & 0.0526 & 0.0781 & 0.1290 & 0.0264 & 0.0337 & 0.0438 \\
CORONA~\cite{corona} & SIGIR & & \underline{0.0616} & \underline{0.0938} & 0.1452 & \underline{0.0279} & \underline{0.0416} & 0.0487 \\
\textbf{ADEPT (Ours)} & - & & \textbf{0.0786} & \textbf{0.1176} & \textbf{0.1984} & \textbf{0.0408} & \textbf{0.0504} & \textbf{0.0664} \\ \hline
Improv. &- & & +27.6\% & +25.4\% & +23.4\% & +46.2\% & +21.2\% & +33.6\% \\ \hline
LightGCN~\cite{he2020lightgcn} & SIGIR & \multirow{11}{*}{Steam} & 0.0847 & 0.1338 & 0.2330 & 0.0686 & 0.0852 & 0.1143 \\
LightGCL~\cite{cai2023lightgcl} & ICLR & & 0.0660 & 0.1012 & 0.1645 & 0.0531 & 0.0651 & 0.0840 \\
SimGCL~\cite{yu2022simgcl} & SIGIR & & 0.0653 & 0.0980 & 0.1604 & 0.0528 & 0.0639 & 0.0822 \\
RDGCL~\cite{rdgcl} & arXiv & & 0.0908 & 0.1418 & 0.2443 & 0.0718 & 0.0910 & 0.1209 \\
RaDAR~\cite{Huang_2026} & WWW & & 0.0859 & 0.1336 & 0.2275 & 0.0668 & 0.0850 & 0.1132 \\
\cline{1-2}\cline{4-9}
RLMRec~\cite{rlmrec} & WWW & & 0.0907 & 0.1433 & 0.2504 & 0.0729 & 0.0907 & 0.1230 \\
LATTICE~\cite{lattice} & ACM MM & & 0.0877 & 0.1379 & 0.2398 & 0.0709 & 0.0879 & 0.1179 \\
MMSSL~\cite{mmssl} & WWW & & 0.0864 & 0.1373 & 0.2426 & 0.0708 & 0.0908 & 0.1146 \\
LLMRec~\cite{llmrec} & WSDM & & 0.0926 & 0.1453 & 0.2497 & 0.0722 & 0.0913 & 0.1231 \\
CORONA~\cite{corona} & SIGIR & & \underline{0.0932} & \underline{0.1472} & \underline{0.2512} & \underline{0.0732} & \underline{0.0917} & \underline{0.1235} \\
\textbf{ADEPT (Ours)} & - & & \textbf{0.1029} & \textbf{0.1629} & \textbf{0.2796} & \textbf{0.0746} & \textbf{0.0948} & \textbf{0.1284} \\ \hline
Improv. & - & & +10.4\% & +10.7\% & +11.3\% & +1.9\% & +3.4\% & +4.0\% \\ \hline
LightGCN~\cite{he2020lightgcn} & SIGIR & \multirow{11}{*}{Amazon-book} & 0.1116 & 0.1566 & 0.2420 & 0.0854 & 0.1004 & 0.1244 \\
LightGCL~\cite{cai2023lightgcl} & ICLR & & 0.1144 & 0.1628 & 0.2509 & \underline{0.0890} & 0.1048 & 0.1295 \\
SimGCL~\cite{yu2022simgcl} & SIGIR & & 0.0847 & 0.1181 & 0.1801 & 0.0655 & 0.0765 & 0.0940 \\
RDGCL~\cite{rdgcl} & arXiv & & 0.1046 & 0.1513 & 0.2419 & 0.0798 & 0.0951 & 0.1205 \\
RaDAR~\cite{Huang_2026} & WWW & & 0.1085 & 0.1631 & 0.2646 & 0.0803 & 0.1000 & 0.1290 \\
\cline{1-2}\cline{4-9}
RLMRec~\cite{rlmrec} & WWW & & 0.1046 & 0.1563 & 0.2556 & 0.0797 & 0.0966 & 0.1244 \\
LATTICE~\cite{lattice} & ACM MM & & 0.0980 & 0.1469 & 0.2414 & 0.0747 & 0.0907 & 0.1172 \\
MMSSL~\cite{mmssl} & WWW & & 0.1050 & 0.1566 & 0.2528 & 0.0809 & 0.0977 & 0.1246 \\
LLMRec~\cite{llmrec} & WSDM & & 0.1063 & 0.1593 & 0.2547 & 0.0814 & 0.0985 & 0.1254 \\
CORONA~\cite{corona} & SIGIR & & \underline{0.1206} & \underline{0.1857} & \underline{0.3048} & 0.0855 & \underline{0.1089} & \underline{0.1299} \\
\textbf{ADEPT (Ours)} & - & & \textbf{0.1338} & \textbf{0.1899} & \textbf{0.3164} & \textbf{0.1063} & \textbf{0.1242} & \textbf{0.1508} \\ \hline
Improv. & - & & +10.9\% & +2.3\% & +3.8\% & +19.4\% & +14.0\% & +16.1\% \\
%\bottomrule
\hline
\end{tabular}
\normalsize
\caption{The overall performance comparisons on three datasets. The best results are in \textbf{bold} and the second-best are \underline{underlined}. ``Improv.'' denotes the relative improvement over the best baseline.}
\label{tab:overall}
\end{table*}

\subsection{Main Results}
\noindent Table~\ref{tab:overall} presents the overall performance of ADEPT and all baselines on three datasets. ADEPT achieves the best Recall@10/20/50 and NDCG@10/20/50 on all three datasets. It outperforms the strongest baseline by an average of 12.8\% in Recall@20 and 12.9\% in NDCG@20. These consistent gains support the effectiveness of the three designs working together. CORONA is the strongest baseline and ranks second on most metrics. The remaining LLM-enhanced and graph-based methods provide inconsistent gains over LightGCN. This suggests that semantic enrichment or contrastive regularization alone is insufficient without adapting the retrieval scope, propagation process, and final signal fusion.

\begin{table}[ht]
\centering
\small
\renewcommand\arraystretch{1.05}
\setlength{\tabcolsep}{2pt}
\begin{tabular}{lcccccc}
\toprule
\multirow{2}{*}{Variant} & \multicolumn{2}{c}{Netflix} & \multicolumn{2}{c}{Steam} & \multicolumn{2}{c}{Amazon-book} \\
\cmidrule(lr){2-3} \cmidrule(lr){4-5} \cmidrule(lr){6-7}
 & R@10 & N@10 & R@10 & N@10 & R@10 & N@10 \\
\midrule
ADEPT (Full) & \textbf{0.0786} & \textbf{0.0408} & \textbf{0.1029} & \textbf{0.0746} & \textbf{0.1338} & \textbf{0.1063} \\
\midrule
w/o AG       & 0.0689 & 0.0367 & 0.0978 & 0.0714 & 0.1073 & 0.0831 \\
w/o DualEvo  & 0.0551 & 0.0257 & 0.0931 & 0.0696 & 0.1003 & 0.0777 \\
w/o CL       & 0.0636 & 0.0331 & 0.0903 & 0.0664 & 0.1199 & 0.0962 \\
w/o MSF      & 0.0732 & 0.0377 & 0.1022 & 0.0743 & 0.1256 & 0.1019 \\
w/o CF-Vote  & 0.0737 & 0.0378 & 0.1028 & 0.0745 & 0.1259 & 0.1020 \\
w/o Sem      & 0.0743 & 0.0379 & 0.1025 & 0.0744 & 0.1289 & 0.1043 \\
\bottomrule
\end{tabular}
\normalsize
\caption{The ablation study on three datasets.}
\label{tab:ablation}
\end{table}

\subsection{Ablation Experiments}
\label{sec:ablation}
\noindent Table~\ref{tab:ablation} shows that removing any module consistently reduces performance on Netflix, Steam, and Amazon-book. Thus, all three components contribute to the full model. \textbf{w/o DualEvo} causes the largest degradation in most settings. This result highlights the importance of dual-path evolution and its contrastive supervision. The frequency decomposition provides complementary low- and high-frequency representations, while the contrastive objective regularizes their alignment without stochastic graph augmentation. \textbf{w/o AG} also produces a substantial drop, validating that personalized granularity accommodates heterogeneous users better than a fixed-$K$ strategy. \textbf{w/o CL} degrades performance on all three datasets, showing that contrastive self-supervision contributes beyond the dual-path architecture alone. Finally, \textbf{w/o MSF} consistently reduces performance, indicating that CF votes and semantic similarity provide ranking evidence beyond the GNN score.

\subsection{Further Discussions and Analyses}
\begin{figure}[t]
  \centering
  \includegraphics[width=\columnwidth]{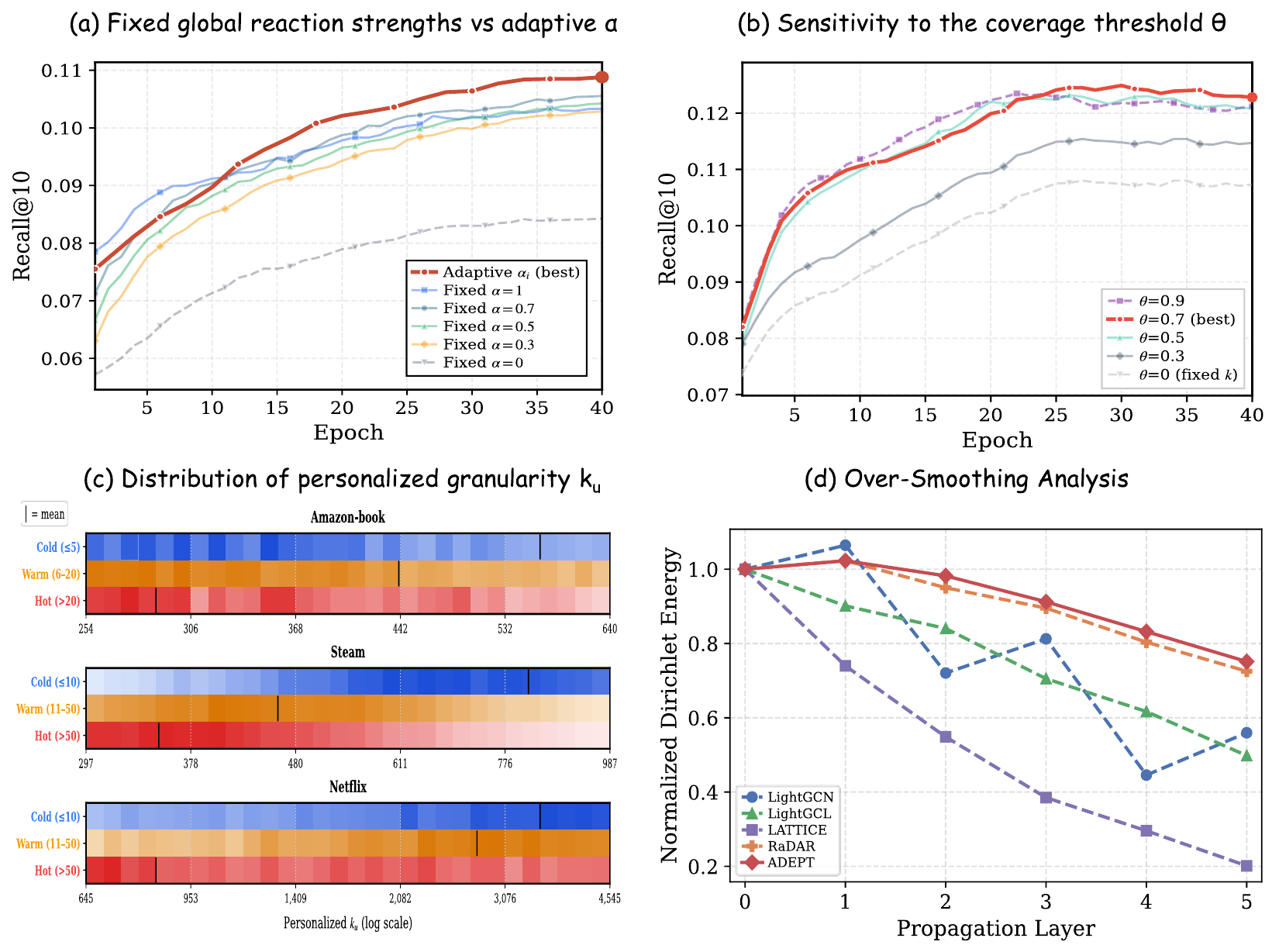}
  \caption{Summary of analytical experiments. (a) Recall@10 trajectories of fixed global reaction strengths and adaptive $\alpha_i$ on Amazon-book over 40 epochs without MSF. (b) Sensitivity to the coverage threshold $\theta$ for adaptive granularity pseudo-label generation. (c) Distribution of personalized granularity $k_u^*$ for users with different activity levels on three datasets. (d) Over-smoothing analysis: Dirichlet energy as a function of propagation layers for different GNN variants.}
  \label{fig:experiment_res}
\end{figure}

\noindent \textbf{Discussion 1: Adaptive Reaction Strength Analysis.}
% \subsubsection{Hyperparameter Sensitivity Analysis} 
We analyze the adaptive reaction strength and the coverage-threshold hyperparameter. (1) \textbf{Adaptive Reaction Strength $\alpha$.} ADEPT learns the degree-dependent $\alpha_i$ in Eq.~\ref{eq:adaptive_alpha} instead of using one global value. We compare it with fixed $\alpha \in \{0, 0.3, 0.5, 0.7, 1.0\}$ under the same settings. Figure~\ref{fig:experiment_res}(a) identifies $\alpha=0.7$ as the best fixed choice. At epoch 40, adaptive $\alpha_i$ reaches R@10$=0.1088$, exceeding the best fixed result of $0.1055$. This comparison shows that adapting the reaction strength to local degree is more effective than applying the same correction to every node. The learned $\alpha_i$ distribution in Appendix F further shows that ADEPT assigns stronger reaction corrections to sparser users. (2) \textbf{Coverage Threshold $\theta$ for Adaptive Granularity.} The threshold $\theta$ in Eq.~\ref{eq:pseudo_label} determines when pseudo-label generation stops expanding a retrieved neighborhood. With a low threshold (\textit{e.g.}, $\theta=0.3$), the process can stop after a very short prefix. This is particularly harmful for active users. Their retrievers rank relevant neighbors well, but an overly sharp cutoff can still exclude useful neighbors just below the top ranks. With a high threshold (\textit{e.g.}, $\theta=0.9$), active users are forced to include an unnecessarily long tail even when the retrieved prefix already provides sufficient relevant signal. This introduces weakly related neighbors. For sparse users, retrieval is less stable and coverage can change abruptly when one more candidate is added. A fixed threshold is therefore harder to set reliably for them. Figure~\ref{fig:experiment_res}(b) shows that $\theta=0.7$ best balances missed relevant neighbors against injected noise.\par

\noindent \textbf{Discussion 2: Distribution of Adaptive Granularity.} We visualize the personalized subgraph size $k_u^*$ across user activity groups. Following prior work~\cite{corona}, users are partitioned into \textbf{Cold} ($\leq 5$ interactions for Amazon-book, $\leq 10$ for Netflix and Steam), \textbf{Warm} (6--20 for Amazon-book, 11--50 for Netflix and Steam), and \textbf{Hot} ($> 20$ for Amazon-book, $> 50$ for Netflix and Steam). Figure~\ref{fig:experiment_res}(c) reveals clear differences in the average granularity required by these groups. Hot users consistently use the smallest subgraphs, whereas Cold and Warm users require larger ones. On Netflix, for example, the mean $k_u^*$ is 894 for Hot users and 3,446 for Cold users. Importantly, this gap does not mean that Cold users intrinsically require more relevant neighbors. Instead, their relevant co-interaction users are ranked less densely by the retriever, so a longer prefix is needed to reach the same coverage target. These group-level differences show that heterogeneous users require different subgraph sizes, supporting our adaptive subgraph construction rather than a single fixed $K$ for all users.

\noindent \textbf{Discussion 3: Over-Smoothing Analysis.}
\noindent To verify that the reaction-diffusion mechanism mitigates over-smoothing, we compare ADEPT with four representative baselines---LightGCN, LightGCL, LATTICE, and RaDAR---which employ different GNN variants. We measure the Dirichlet energy~\cite{cai2020dirichlet} of their node embeddings as a function of the number of propagation layers. The Dirichlet energy quantifies the smoothness of node representations, defined as:
\begin{equation}
\mathcal{E}(\mathbf{E}) = \frac{1}{|\mathcal{U}\cup\mathcal{V}|}\sum_{i\in\mathcal{U}\cup\mathcal{V}}\sum_{j\in\mathcal{N}_i}\|\mathbf{E}_i - \mathbf{E}_j\|_2^2,
\end{equation}
where $\mathcal{N}_i$ denotes the one-hop neighborhood of node $i$. As shown in Figure~\ref{fig:experiment_res}(d), the Dirichlet energy of all four GNN variants decreases as propagation proceeds, indicating progressive over-smoothing. In contrast, ADEPT maintains the highest Dirichlet energy at deeper layers across these different GNN variants. These results suggest that the reaction component helps mitigate over-smoothing.

\begin{figure}[htbp]
  \centering
  \includegraphics[width=\columnwidth]{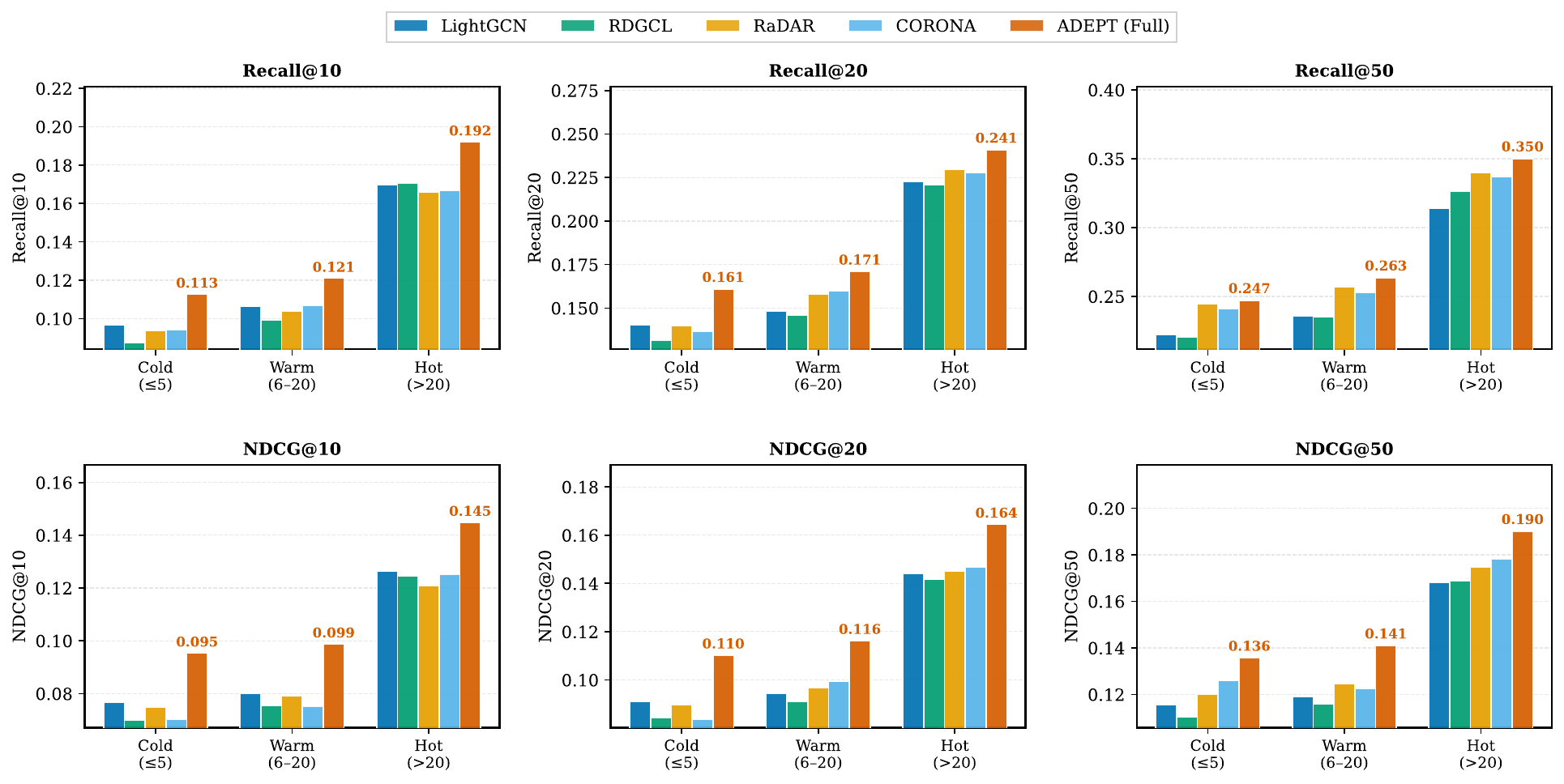}
  \caption{Performance across users of different sparsity levels on Amazon-book dataset.}
  \label{fig:sparsity}
\end{figure}

\paragraph{Discussion 4: Performance Across User Sparsity Levels.}
\noindent To verify the robustness of ADEPT across users with different sparsity levels, we adopt the same activity-based grouping described above (Cold/Warm/Hot) on Amazon-book and measure metrics for each group separately. The results are shown in Figure~\ref{fig:sparsity}.
ADEPT consistently outperforms baselines across all three groups. Its gains therefore do not come at the cost of any particular user segment. This robustness reflects the three modules working together. AG assigns larger, more inclusive subgraphs to Cold and Warm users to compensate for weaker retrieval signals. DualEvo's node-adaptive $\alpha_i$ preserves more individual-level signal for these sparse nodes. MSF's per-user calibration aligns CF and semantic scores with GNN scores before fusion. Together, these designs prevent any activity group from being systematically underserved.

\section{Conclusion}
In this paper, we present ADEPT, which addresses three overlooked limitations of existing frameworks: user heterogeneity at subgraph construction, the loss of individual preference signals during propagation, and the underuse of complementary evidence at inference. ADEPT combines Adaptive Granularity Subgraph Construction, Dual-Path Graph Evolution with Contrastive Learning, and Per-User Calibrated Multi-Signal Inference. These modules adapt the retrieval scope, propagation process, and final score fusion, respectively. Moreover, extensive experiments on three benchmark datasets show that ADEPT consistently outperforms ten competitive baselines, with particularly clear gains under heterogeneous user-activity settings and robust behavior in practice.

\bibliography{mybib000}

\clearpage
\raggedbottom

\appendix
\section{A. LLM Prompts for User Profile Augmentation}
\label{app:prompts}

\noindent We use GPT-4o-mini to generate a natural-language user profile from each user's interaction history. The prompt is constructed as follows:

\noindent\textbf{System instruction (implicit):} The model acts as a user profile analyst.

\medskip
\noindent\textbf{User message:}

\noindent\texttt{You are required to generate a user profile based on the interaction history below. Each movie includes a title, year, and genre. You will use this history to make reasonable inferences about the user's characteristics.}

\medskip
\noindent\texttt{User history:}\\
\texttt{[<item\_id>] <year>, <title>}\\
\texttt{[<item\_id>] <year>, <title>}\\
\texttt{...}

\medskip
\noindent\texttt{Please infer the user's information in the format below. Base your answers on the movie history and do not use `unknown' as a response. You must infer from the patterns and information given.}

\medskip
\noindent\texttt{Final output format:}\\
\texttt{\{}\\
\texttt{\ \ `summary': interaction history summary,}\\
\texttt{\ \ `age': user's likely age,}\\
\texttt{\ \ `gender': user's likely gender,}\\
\texttt{\ \ `liked genre': user's likely liked genre,}\\
\texttt{\ \ `disliked genre': user's likely disliked genre,}\\
\texttt{\ \ `liked directors': user's likely liked directors,}\\
\texttt{\ \ `country': user's likely country,}\\
\texttt{\ \ `language': user's likely language,}\\
\texttt{\ \ `explanation': why you made such guesses based on the history}\\
\texttt{\}}

\noindent The generated profile text is then encoded by \texttt{text-embedding-ada-002} to produce the user LLM embedding $\mathbf{f}_u \in \mathbb{R}^{1536}$, which is subsequently projected to dimension $d$ via SVD for GNN initialization.

\section{B. Detailed Implementation Settings}
\label{app:impl}

\noindent For the LLM-based retrieval stages, we follow the setup of CORONA~\cite{corona}. We use GPT-4o-mini for preference and intent reasoning and text-embedding-ada-002 to encode textual features into $d_0 = 1536$ dimensional embeddings. For the adaptive granularity controller, the MLP has two hidden layers with dimensions $[256, 128]$ and ReLU activations. It is trained for 50 epochs with Adam at a learning rate of $3 \times 10^{-4}$.

For the GNN ranker, we use AdamW with cosine annealing and degree-aware edge dropout. Most hyperparameters are shared across datasets, while a few are tuned per dataset; Table~\ref{tab:hyperparams} reports all per-dataset settings. The SVD-based semantic projection reduces the $d_0 = 1536$ LLM embeddings to $d$ dimensions for each dataset. The CF vote weight $\beta$ and semantic weight $\gamma$ in Eq.~(15) of the main paper are tuned on the validation set; their final values appear in Table~\ref{tab:hyperparams}. The numerical stability constant in Eq.~(14) of the main paper is $\epsilon = 10^{-8}$. All remaining optimization settings, including ranking temperature $\tau_r$, learning rate, batch size, and negative sampling, follow the default configuration.

\begin{table}[ht]
\centering
\small
\renewcommand\arraystretch{1.05}
\setlength{\tabcolsep}{5pt}
\begin{tabular}{lccc}
\toprule
Hyperparameter & Netflix & Steam & Amazon-book \\
\midrule
Embedding dim $d$                        & 128       & 384       & 384       \\
Evolution steps $T$                      & 4         & 4         & 4         \\
Step size $\Delta t$                     & 0.5       & 2.0       & 2.0       \\
Contrastive weight $\lambda_{\text{CL}}$ & 1.0       & 1.0       & 1.0       \\
Contrastive temp.\ $\tau_{\text{cl}}$    & 0.2       & 0.1       & 0.1       \\
$L_2$ weight $\lambda_2$                 & $10^{-5}$ & $10^{-5}$ & $10^{-5}$ \\
CF fusion weight $\beta$                 & 0.03      & 0.02      & 0.17      \\
Semantic fusion weight $\gamma$          & 0.04      & 0.06      & 0.13      \\
Training epochs                          & 60        & 200       & 200        \\
Early-stop patience                      & 5         & 5         & 5         \\
Edge dropout                             & 0.6       & 0.6       & 0.6       \\
\bottomrule
\end{tabular}
\normalsize
\caption{Per-dataset hyperparameter settings of ADEPT. Remaining optimization settings follow the default configuration.}
\label{tab:hyperparams}
\end{table}

\section{C. Dataset Details}
\label{app:datasets}

\noindent We evaluate ADEPT on three publicly available benchmark datasets widely used in prior work~\cite{corona,llmrec,rlmrec}: \textbf{Netflix}, \textbf{Steam}, and \textbf{Amazon-book}. Netflix is a large-scale movie-rating dataset with rich side information, including movie title, year, director, country, and language. Steam is a large-scale video-game platform dataset containing purchase and review interactions. Following the processing pipeline of RLMRec~\cite{rlmrec}, each Steam user and item is additionally paired with an LLM-generated textual profile. Amazon-book~\cite{he2020lightgcn} is a product-review dataset in the books domain with textual item descriptions and user review histories. For all datasets, we binarize interactions by treating all observed ratings as positive feedback. Each user's interaction history is chronologically split into training, validation, and test sets. Table~\ref{tab:datasets} summarizes the dataset statistics.

\begin{table}[ht]
\centering
\small
\renewcommand\arraystretch{0.81}
\setlength{\tabcolsep}{3.5pt}
\begin{tabular}{lcccc}
\toprule
Dataset & \#Users & \#Items & \#Interactions & Density \\
\midrule
Netflix        & 13,187 & 17,366 &  68,933 & $3.0\times10^{-4}$ \\
Steam          & 23,310 &  5,237 & 525,922 & $4.3\times10^{-3}$ \\
Amazon-book    & 11,000 &  9,332 & 120,464 & $1.2\times10^{-3}$ \\
\bottomrule
\end{tabular}
\normalsize
\caption{Statistics of the experimental datasets.}
\label{tab:datasets}
\end{table}

\section{D. Signal Reliability Analysis}
\label{app:signal_reliability}

\begin{figure}[ht]
  \centering
  \includegraphics[width=\columnwidth]{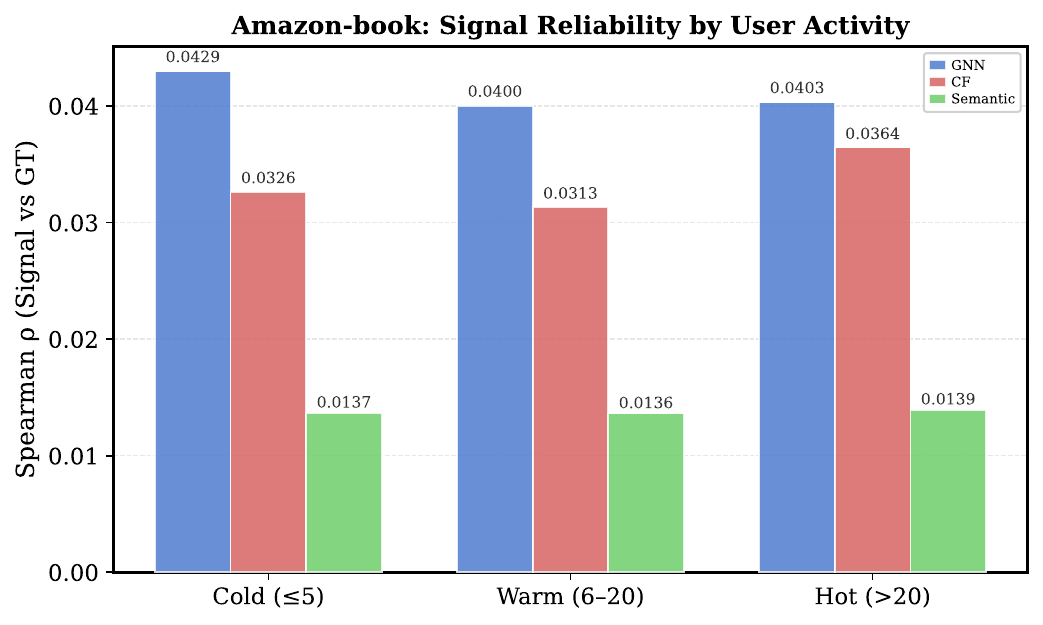}
  \caption{Mean Spearman $\rho$ between each signal and ground-truth labels, grouped by user activity on Amazon-book. GNN structural scores are most reliable across all groups. CF reliability increases with activity (cold: $\rho{=}0.033$, hot: $\rho{=}0.036$), as denser interaction histories provide richer co-occurrence evidence. Semantic scores remain consistently low ($\rho{\approx}0.014$) but stable across groups.}
  \label{fig:signal_reliability}
\end{figure}

\noindent To empirically motivate per-user calibrated multi-signal inference, we measure the \emph{reliability} of each scoring signal across three user-activity groups, for $s \in \{\text{GNN},\text{CF},\text{Semantic}\}$. Specifically, for each test user $u$ with candidate set $\mathcal{C}_u$, we compute the Spearman rank correlation coefficient $\rho$ between the signal's normalized score vector over $\mathcal{C}_u$ and the ground-truth binary label vector (1 for positive items, 0 otherwise):
\begin{equation}
\rho_s(u) = \mathrm{SpearmanR}\bigl(\mathbf{s}_u^{(s)},\, \mathbf{y}_u\bigr),
\end{equation}
where $\mathbf{s}_u^{(s)} \in \mathbb{R}^{|\mathcal{C}_u|}$ is the min-max normalized score vector of signal $s$ and $\mathbf{y}_u \in \{0,1\}^{|\mathcal{C}_u|}$ is the label vector. A higher $\rho$ indicates that the signal more reliably ranks positive items above negative ones for that user. We average $\rho_s(u)$ within each activity group (cold: $\leq 5$ interactions; warm: $6$--$20$; hot: $>20$) on Amazon-book; results are shown in Figure~\ref{fig:signal_reliability}.

\noindent Three observations stand out. \textbf{(i)}~Signal reliability is heterogeneous: the three signals exhibit substantially different $\rho$ values, indicating different levels of ranking association. \textbf{(ii)}~The relative reliability of CF and Semantic signals varies by user group. CF benefits disproportionately from user activity, whereas Semantic remains relatively flat. Thus, a fixed global fusion rule may not be equally suitable for all users. \textbf{(iii)}~GNN provides the strongest baseline signal across all groups, but CF and Semantic can still provide complementary gains. These patterns justify the per-user calibrated fusion in ADEPT. Per-user min-max calibration aligns score scales before fusion with shared weights $(1{-}\beta{-}\gamma, \beta, \gamma)$. The correlations above are label-based diagnostics, not reliability estimates produced by calibration.

\section{E. Full Ablation Results}
\label{app:full_ablation}

\noindent We design six ablation variants. \textbf{w/o AG} replaces the adaptive granularity controller with a globally fixed $K$, set to the mean pseudo-label $\bar{k}^* = \frac{1}{|\mathcal{U}_{\text{tr}}|}\sum_u k_u^*$ over training users. \textbf{w/o DualEvo} replaces the dual-path evolution module with standard LightGCN message passing. \textbf{w/o CL} retains reaction-diffusion evolution but disables the dual-view contrastive loss ($\lambda_{\text{CL}}=0$). \textbf{w/o MSF} uses only the GNN score for inference ($\beta = \gamma = 0$). Finally, \textbf{w/o CF-Vote} and \textbf{w/o Sem} remove the CF vote count ($\beta = 0$) and semantic-similarity ($\gamma = 0$) signals, respectively.

\noindent Tables~\ref{tab:ablation_full_netflix}--\ref{tab:ablation_full_amazon} report the complete ablation results for all remaining metrics (R@20, R@50, N@20, N@50), complementing the R@10 and N@10 results shown in Table~2 of the main paper. All six ablation variants are now available on all three datasets. To fit within column width without resizing, results for each dataset are given in a separate table.

\begin{table}[ht]
\centering
\renewcommand\arraystretch{0.9}
\begin{tabular}{lcccc}
\toprule
Variant & R@20 & R@50 & N@20 & N@50 \\
\midrule
ADEPT (Full) & \textbf{0.1176} & \textbf{0.1984} & \textbf{0.0504} & \textbf{0.0664} \\
\midrule
w/o AG      & 0.1171 & 0.1981 & 0.0488 & 0.0651 \\
w/o DualEvo & 0.0737 & 0.1360 & 0.0305 & 0.0427 \\
w/o CL      & 0.0921 & 0.1528 & 0.0399 & 0.0519 \\
w/o MSF     & 0.1095 & 0.1919 & 0.0468 & 0.0631 \\
w/o CF-Vote & 0.1117 & 0.1930 & 0.0472 & 0.0632 \\
w/o Sem     & 0.1100 & 0.1902 & 0.0464 & 0.0623 \\
\bottomrule
\end{tabular}
\normalsize
\caption{Full ablation study on Netflix (R@20, R@50, N@20, N@50).}
\label{tab:ablation_full_netflix}
\end{table}

\begin{table}[ht]
\centering
\renewcommand\arraystretch{0.9}
\begin{tabular}{lcccc}
\toprule
Variant & R@20 & R@50 & N@20 & N@50 \\
\midrule
ADEPT (Full) & \textbf{0.1629} & \textbf{0.2796} & \textbf{0.0948} & \textbf{0.1284} \\
\midrule
w/o AG      & 0.1551 & 0.2670 & 0.0946 & 0.1270 \\
w/o DualEvo & 0.1488 & 0.2531 & 0.0884 & 0.1185 \\
w/o CL      & 0.1453 & 0.2522 & 0.0851 & 0.1158 \\
w/o MSF     & 0.1617 & 0.2775 & 0.0941 & 0.1281 \\
w/o CF-Vote & 0.1627 & 0.2794 & 0.0947 & 0.1283 \\
w/o Sem     & 0.1624 & 0.2785 & 0.0944 & 0.1282 \\
\bottomrule
\end{tabular}
\normalsize
\caption{Full ablation study on Steam (R@20, R@50, N@20, N@50).}
\label{tab:ablation_full_steam}
\end{table}

\begin{table}[ht]
\centering
\renewcommand\arraystretch{0.9}
\begin{tabular}{lcccc}
\toprule
Variant & R@20 & R@50 & N@20 & N@50 \\
\midrule
ADEPT (Full) & \textbf{0.1899} & \textbf{0.3164} & \textbf{0.1242} & \textbf{0.1508} \\
\midrule
w/o AG      & 0.1567 & 0.2538 & 0.0991 & 0.1262 \\
w/o DualEvo & 0.1453 & 0.2247 & 0.0922 & 0.1144 \\
w/o CL      & 0.1715 & 0.2643 & 0.1125 & 0.1385 \\
w/o MSF     & 0.1771 & 0.2963 & 0.1185 & 0.1431 \\
w/o CF-Vote & 0.1784 & 0.3011 & 0.1191 & 0.1436 \\
w/o Sem     & 0.1813 & 0.3063 & 0.1212 & 0.1460 \\
\bottomrule
\end{tabular}
\normalsize
\caption{Full ablation study on Amazon-book (R@20, R@50, N@20, N@50).}
\label{tab:ablation_full_amazon}
\end{table}

\section{F. Distribution of Learned Adaptive Reaction Strength}
\label{app:alpha_distribution}

\begin{figure}[ht]
  \centering
  \includegraphics[width=\columnwidth]{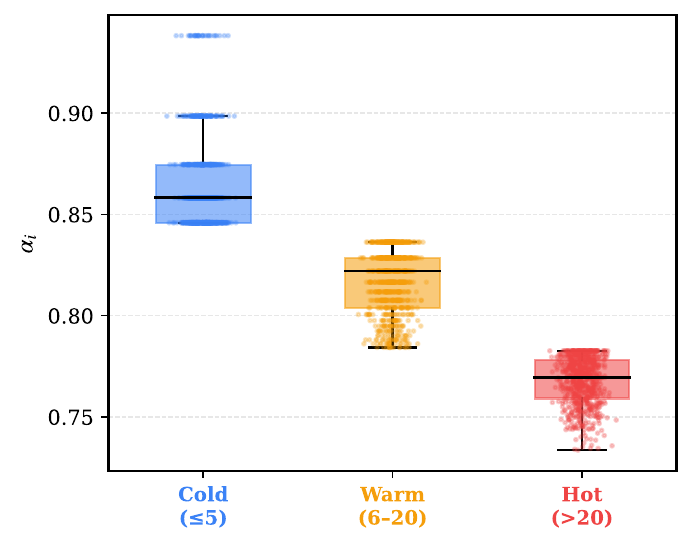}
  \caption{Distribution of learned node-adaptive reaction strength $\alpha_i$ across user activity groups on Amazon-book.}
  \label{fig:alpha_distribution}
\end{figure}

\noindent To complement the controlled performance comparison in the main paper, we visualize how the learned node-adaptive reaction strength is allocated across user activity groups on Amazon-book. We use each user's training interaction count as a proxy for local degree and compute $\alpha_i$ using the learned parameters in Eq.~(9) of the main paper. As shown in Figure~\ref{fig:alpha_distribution}, the mean $\alpha_i$ decreases from Cold (0.864) to Warm (0.817) to Hot (0.768) users. This pattern is consistent with the intended allocation. Sparse users receive a stronger high-frequency correction, whereas dense users rely relatively more on diffusion. Figure~3(a) of the main paper further shows that this adaptive allocation is more effective than any tested fixed reaction strength.

\section{G. Sensitivity to Contrastive Loss Weight $\lambda_{\text{CL}}$}
\label{app:lambda}

\begin{figure}[ht]
  \centering
  \includegraphics[width=\columnwidth]{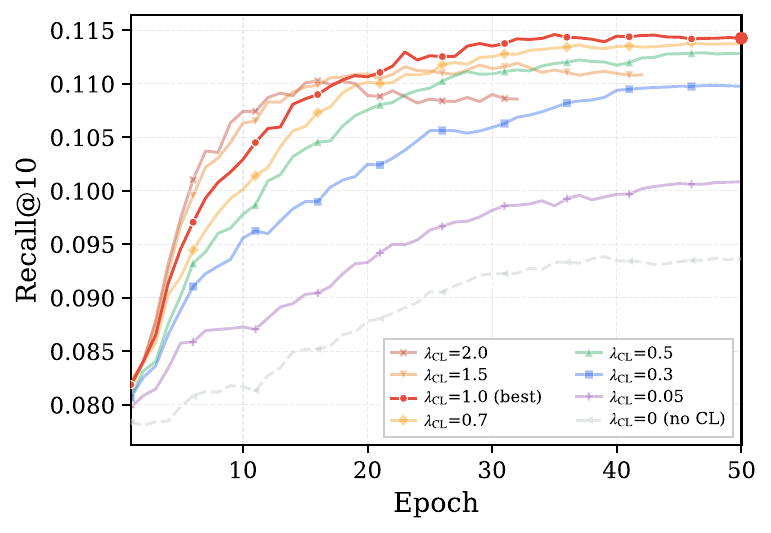}
  \caption{Sensitivity to the contrastive loss weight $\lambda_{\text{CL}}$ on Amazon-book. $\lambda_{\text{CL}} = 0$ disables contrastive learning.}
  \label{fig:lambda}
\end{figure}

\noindent The contrastive loss weight $\lambda_{\text{CL}}$ balances the sampled softmax ranking loss and the InfoNCE contrastive loss from the dual-view reaction-diffusion augmentation. We vary $\lambda_{\text{CL}}$ in $\{0, 0.05, 0.1, 0.3, 0.5, 0.7, 1.0, 1.5, 2.0\}$ on Amazon-book and present the results in Figure~\ref{fig:lambda}.

\noindent When $\lambda_{\text{CL}} = 0$, contrastive learning is disabled. The model then relies solely on the sampled-softmax ranking objective and loses the regularization benefit of the dual-view self-supervised signal. As $\lambda_{\text{CL}}$ increases, performance improves because the contrastive objective encourages representations that generalize better on small personalized subgraphs. Performance peaks at $\lambda_{\text{CL}} = 1.0$ (R@10\,=\,0.1146). Beyond this point, an excessively large $\lambda_{\text{CL}}$ (e.g., $\geq 1.5$) causes the contrastive loss to dominate the total objective. The model then emphasizes representation alignment over ranking accuracy, degrading recommendation performance.

\section{H. Sensitivity to Coverage Threshold $\theta$}
\label{app:sensitivity_theta}

\noindent The coverage threshold $\theta$ in Eq.~(2) of the main paper governs the pseudo-label generation for the granularity controller: it defines the minimum fraction of positive co-interaction users that the retrieved top-$k$ set must cover before $k$ is accepted as the pseudo-label. We vary $\theta \in \{0, 0.1, 0.2, 0.3, 0.4, 0.5, 0.6, 0.7, 0.8, 0.9, 1.0\}$ on Amazon-book and report Recall@10 and NDCG@10 in Table~\ref{tab:sens_theta}.

\begin{table}[ht]
\centering
\small
\begin{tabular*}{\columnwidth}{@{\extracolsep{\fill}}ccc}
\toprule
$\theta$ & R@10 & NDCG@10 \\
\midrule
0.0 & 0.0886 & 0.0667 \\
0.1 & 0.0921 & 0.0710 \\
0.2 & 0.0958 & 0.0745 \\
0.3 & 0.0971 & 0.0763 \\
0.4 & 0.0995 & 0.0780 \\
0.5 & 0.1012 & 0.0794 \\
0.6 & 0.1039 & 0.0806 \\
0.7 & \textbf{0.1056} & 0.0811 \\
0.8 & 0.1052 & 0.0811 \\
0.9 & 0.1051 & 0.0812 \\
1.0 & 0.1054 & \textbf{0.0813} \\
\bottomrule
\end{tabular*}
\normalsize
\caption{Sensitivity to coverage threshold $\theta$ on Amazon-book. Best in \textbf{bold}.}
\label{tab:sens_theta}
\end{table}

\noindent When $\theta=0$, the controller always assigns the minimum $k_{\min}$, resulting in severely under-retrieved subgraphs (R@10\,=\,0.0886). As $\theta$ increases, the controller expands subgraphs until sufficient positive-user coverage is achieved. R@10 improves steadily and peaks at $\theta=0.7$ (+19.2\% R@10 over $\theta=0$). Beyond $\theta=0.7$, gains plateau: $\theta \in \{0.8, 0.9, 1.0\}$ all yield similar R@10 values around 0.105. Near-complete coverage can force very large subgraphs for sparse users, introducing noise that offsets the additional coverage. We therefore adopt $\theta=0.7$ as the default across datasets.

\section{I. Complexity Analysis}
\label{app:complexity}

\noindent \textbf{Time complexity.} Let $|\mathcal{E}_u|$ denote the number of edges in user $u$'s personalized subgraph and $T$ the number of reaction-diffusion steps. The per-user forward pass costs $O(T \cdot |\mathcal{E}_u| \cdot d)$ for the GNN, $O(|\mathcal{V}_u|)$ for CF vote counting, and $O(|\mathcal{V}_u| \cdot d)$ for semantic scoring. The GNN term dominates, giving a total cost of $O(T \cdot |\mathcal{E}_u| \cdot d)$. Since subgraph sizes are bounded by $k_{\max}$, the worst-case cost is $O(T \cdot k_{\max}^2 \cdot d)$, well below the $O(|\mathcal{E}| \cdot d)$ cost of full-graph propagation. Empirically, ADEPT's inference takes 0.85\,s on Amazon-book, compared with 0.54\,s for full-graph RDGCL. This is a modest 57\% overhead for substantially better accuracy.

\noindent \textbf{Space complexity.} ADEPT stores user and item embeddings in $O((M+N) \cdot d)$, plus personalized subgraphs on disk. The controller MLP adds $O(d_0 \cdot 256 + 256 \cdot 128)$ parameters, negligible compared to the GNN embedding table.

\FloatBarrier
% Additional experiments: each result table stays with its explanation.
\section{J. Additional Fusion Comparisons}
\label{app:additional_fusion}
We compare four inference configurations on Netflix, Steam, and Amazon-book:
global weighted fusion, uncalibrated fusion, user-conditioned gating, and
ADEPT's per-user calibrated fusion. Table~\ref{tab:fusion_controls} reports
R@10 and N@10 separately for each configuration. These controls complement
the module-removal ablations by directly comparing alternative ways to combine
the scoring signals.

\par\smallskip
\noindent\begin{minipage}{\columnwidth}
\centering
\small
\setlength{\tabcolsep}{3pt}
\begin{tabular}{llccc}
\toprule
Configuration & Metric & Netflix & Steam & Amazon\\
\midrule
\multirow{2}{*}{Global weighted} & R@10 & 0.0748 & 0.1006 & 0.1281\\
 & N@10 & 0.0389 & 0.0745 & 0.0992\\
\multirow{2}{*}{Uncalibrated} & R@10 & 0.0580 & 0.0600 & 0.0849\\
 & N@10 & 0.0271 & 0.0480 & 0.0643\\
\multirow{2}{*}{User gating} & R@10 & 0.0744 & 0.1004 & 0.1286\\
 & N@10 & 0.0387 & 0.0740 & 0.0995\\
\multirow{2}{*}{ADEPT} & R@10 & \textbf{0.0786} & \textbf{0.1029} & \textbf{0.1338}\\
 & N@10 & \textbf{0.0408} & \textbf{0.0746} & \textbf{0.1063}\\
\bottomrule
\end{tabular}
\normalsize
\captionof{table}{Fusion controls. User gating denotes the user-conditioned gating comparator.}
\label{tab:fusion_controls}
\end{minipage}
\par\smallskip

ADEPT has the highest point estimates for both metrics on all three datasets
in this comparison. Uncalibrated fusion performs substantially worse,
supporting the use of score calibration before combining heterogeneous signals.
The improvement over global weighted fusion is smaller on Steam than on the
other datasets, particularly for N@10.

We additionally examine the Amazon-book activity groups defined in the main
paper. Table~\ref{tab:fusion_activity} reports absolute metric gains over global
weighted fusion, rather than the groups' raw metric values.

\par\smallskip
\noindent\begin{minipage}{\columnwidth}
\centering
\begin{tabular}{lcc}
\toprule
Activity group & $\Delta$R@10 & $\Delta$N@10\\
\midrule
Cold & +0.00827 & +0.00902\\
Warm & +0.00437 & +0.00602\\
Hot & +0.00517 & +0.00712\\
\bottomrule
\end{tabular}
\normalsize
\captionof{table}{Absolute Amazon-book gains over global weighted fusion.}
\label{tab:fusion_activity}
\end{minipage}
\par\smallskip

Both metrics improve in the Cold, Warm, and Hot groups. The gains are therefore
not confined to one activity range in this evaluation. This group-level
comparison complements the aggregate dataset results above.

\section{K. Additional Granularity and Budget Comparisons}
\label{app:additional_granularity}
\noindent\textbf{Matched-budget comparison on Steam.}
We first compare AG with the matched-budget setting in
Table~\ref{tab:matched_budget}. Candidate recall measures the coverage of the
retrieved candidate set, whereas R@10 and N@10 evaluate the final recommendation
list. Reporting them together helps distinguish coverage from ranking quality.

\par\smallskip
\noindent\begin{minipage}{\columnwidth}
\centering
\small
\begin{tabular}{lccc}
\toprule
Policy & Candidate recall & R@10 & N@10\\
\midrule
AG & 0.9416 & 0.1029 & 0.0746\\
Matched budget & 0.9452 & 0.0978 & 0.0714\\
\bottomrule
\end{tabular}
\normalsize
\captionof{table}{Reported matched-budget comparison on Steam.}
\label{tab:matched_budget}
\end{minipage}
\par\smallskip

The matched-budget setting has slightly higher candidate recall, but AG has
higher final R@10 and N@10. Thus, higher candidate coverage does not necessarily
give a better top-ranked list in this comparison.

\noindent\textbf{Coverage and ranking on Amazon-book.}
We next compare AG with the fixed neighborhood sizes $K=800$ and $K=3000$.
Table~\ref{tab:coverage_ranking} reports the same three quantities so that the
effect of increasing the neighborhood can be read alongside its ranking result.

\par\smallskip
\noindent\begin{minipage}{\columnwidth}
\centering
\small
\begin{tabular}{lccc}
\toprule
Policy & Candidate recall & R@10 & N@10\\
\midrule
AG & 0.9129 & 0.1338 & 0.1063\\
$K=800$ & 0.9527 & 0.1328 & 0.1057\\
$K=3000$ & 0.9952 & 0.1312 & 0.1048\\
\bottomrule
\end{tabular}
\normalsize
\captionof{table}{Candidate coverage and ranking on Amazon-book.}
\label{tab:coverage_ranking}
\end{minipage}
\par\smallskip

Larger fixed neighborhoods raise candidate recall while slightly reducing
R@10 and N@10 relative to AG. These results illustrate the coverage--ranking
trade-off: retrieving more candidates is not sufficient by itself to improve
the final recommendation list.

\noindent\textbf{Fixed size and simpler extensions on Steam.}
Table~\ref{tab:simple_extensions} includes a fixed retrieval size, CORONA with
a history-based heuristic, and CORONA with MSF. The heuristic allocates $K$
inversely proportional to the square root of user history length. These
comparisons examine simpler alternatives to the complete ADEPT configuration.

\par\smallskip
\noindent\begin{minipage}{\columnwidth}
\centering
\begin{tabular}{lcc}
\toprule
Configuration & R@10 & N@10\\
\midrule
Fixed $K=1000$ & 0.0983 & 0.0724\\
CORONA + history heuristic & 0.0837 & 0.0642\\
CORONA + MSF & 0.0935 & 0.0733\\
ADEPT & \textbf{0.1029} & \textbf{0.0746}\\
\bottomrule
\end{tabular}
\normalsize
\captionof{table}{Reported fixed-size and simpler-extension controls on Steam.}
\label{tab:simple_extensions}
\end{minipage}
\par\smallskip

ADEPT obtains the highest R@10 and N@10 among these configurations. The
CORONA+MSF row evaluates adding the fusion component to that framework, while
the history heuristic and fixed-$K$ row provide alternative retrieval policies.
The rows report their respective configurations rather than an isolated test
of every architectural difference.

\section{L. Results Across Random Seeds}
\label{app:additional_seeds}
We report the mean and sample standard deviation of R@10/20/50 and N@10/20/50
over three random seeds on each dataset. In Table~\ref{tab:seed_results}, the
value before $\pm$ is the mean across runs and the value after it is the sample
standard deviation. This summarizes variation across runs, not across users.

\par\smallskip
\noindent\begin{minipage}{\columnwidth}
\centering
\small
\setlength{\tabcolsep}{3pt}
\begin{tabular}{lccc}
\toprule
Metric & Netflix & Steam & Amazon-book\\
\midrule
R@10 & $0.0781\pm0.0006$ & $0.1029\pm0.0001$ & $0.1337\pm0.0001$\\
R@20 & $0.1181\pm0.0007$ & $0.1628\pm0.0001$ & $0.1898\pm0.0004$\\
R@50 & $0.1981\pm0.0005$ & $0.2795\pm0.0005$ & $0.3162\pm0.0002$\\
N@10 & $0.0404\pm0.0004$ & $0.0749\pm0.0004$ & $0.1057\pm0.0007$\\
N@20 & $0.0496\pm0.0007$ & $0.0950\pm0.0002$ & $0.1241\pm0.0001$\\
N@50 & $0.0662\pm0.0002$ & $0.1278\pm0.0005$ & $0.1506\pm0.0005$\\
\bottomrule
\end{tabular}
\normalsize
\captionof{table}{Reported mean $\pm$ sample standard deviation over three seeds.}
\label{tab:seed_results}
\end{minipage}
\par\smallskip

The results show small across-run variation for the reported configurations.
Including all six metrics gives a broader view of repeatability than reporting
only one cutoff. These summaries supplement the original point estimates in
the main results table.

\section{M. Computational Measurements}
\label{app:additional_efficiency}
Table~\ref{tab:stage_cost} compares ADEPT with CORONA on Netflix and Amazon-book.
G denotes graph construction and I denotes inference, with both times reported
as per-user averages in milliseconds. The final column reports CPU memory
in MiB.

\par\smallskip
\noindent\begin{minipage}{\columnwidth}
\centering
\small
\setlength{\tabcolsep}{3pt}
\begin{tabular}{llrrr}
\toprule
Dataset & Method & G (ms) & I (ms) & CPU (MiB)\\
\midrule
Netflix & ADEPT & 0.949 & 2.539 & 1516\\
Netflix & CORONA & 1.240 & 1.889 & 1560\\
Amazon-book & ADEPT & 0.773 & 3.210 & 1369\\
Amazon-book & CORONA & 2.280 & 2.533 & 1522\\
\bottomrule
\end{tabular}
\normalsize
\captionof{table}{Per-user stages: G is graph construction and I is inference. CPU denotes CPU memory. These are not full-pipeline totals.}
\label{tab:stage_cost}
\end{minipage}
\par\smallskip

For both datasets, ADEPT has lower measured graph-construction time and
higher measured inference time than CORONA. Its reported CPU-memory values
are also lower. These measurements describe a stage-level trade-off and should
be read together with recommendation accuracy; the two stages do not represent
a full pipeline total including all preprocessing and training.

\section{N. Cross-View Diagnostics}
\label{app:additional_views}
We examine the Amazon-book diffusion and reaction views with
$\lambda_{\mathrm{CL}}=0$ and 1. Table~\ref{tab:cross_view} reports cross-view
cosine similarity and the high-frequency energy share of each view. The cosine
quantity describes their consistency, while the two energy shares describe
their measured frequency characteristics.

\par\smallskip
\noindent\begin{minipage}{\columnwidth}
\centering
\small
\setlength{\tabcolsep}{4pt}
\begin{tabular}{cccc}
\toprule
$\lambda_{\mathrm{CL}}$ & Cosine & Reaction HF & Diffusion HF\\
\midrule
0 & 0.3442 & 30.90\% & 5.08\%\\
1 & 0.3723 & 16.23\% & 2.99\%\\
\bottomrule
\end{tabular}
\normalsize
\captionof{table}{Amazon-book alignment/frequency diagnostics. HF is the reported high-frequency energy share.}
\label{tab:cross_view}
\end{minipage}
\par\smallskip

With contrastive learning, cross-view similarity increases and both
high-frequency shares decrease. The reaction view nevertheless retains a
higher high-frequency share than the diffusion view. The measured difference
is attenuated but not eliminated, providing an empirical diagnostic of
consistency and distinction between the two views.

\end{document}